\documentclass[11pt]{article}
\usepackage[margin=1in]{geometry}
\usepackage{amsmath,amssymb,amsthm}
\usepackage{booktabs}
\usepackage{longtable}
\usepackage{array}
\usepackage[hidelinks]{hyperref}

\newcommand{\code}[1]{\texttt{#1}}

\newtheorem{theorem}{Theorem}
\newtheorem{proposition}{Proposition}

\title{A Database of Binary Cyclic Codes of Length up to 256,\\
and 778 Improved Binary Linear Codes}
\author{Scott Duplichan\\
\small Independent researcher, Cypress, TX, USA\\
\small \href{mailto:scott@notabs.org}{scott@notabs.org}}
\date{December 2026}

\begin{document}
\maketitle

\begin{abstract}
We present a database of 15\,019\,032 binary cyclic codes with exactly computed minimum distances.
For every length $n \le 256$ except 252, 254 and 255 it lists one code from each of the 7\,855\,077
classes of cyclic codes that are equal or equivalent under a multiplier; it also lists every class of
length 252 with $k \le 74$, and every class of length 255 whose distance reaches a per-cell threshold
near the lower bound of Grassl's tables. No cyclic code of length up to 256 other than 255 has a
minimum distance above the lower bound of the tables (snapshot of 29 November 2026). Cyclic codes of
length 255 beat the tables in exactly 24 cells, and in each of them the best distance of a cyclic code
is now determined. Used as components in Constructions~X, XX and Y1 (shortening on up to three dual
codewords), together with the standard modifications, its codes of odd length yield 778 binary linear
codes of lengths 108 to 256 whose minimum distance exceeds the lower bound by up to 4, including the
666 of the first version of this paper. The distances were computed with an exact algorithm that
restricts a Brouwer--Zimmermann style enumeration by a staircase condition derived from the cycle
lemma of Dvoretzky and Motzkin; a new enumeration kernel cuts the time for the hardest codes,
$[255,145,31]$ and $[255,144,32]$, from about 56 hours to about 12 hours with the same memory budget
of 16~GiB, and to about one hour with 54~GiB. The database can be browsed
at \url{https://binarycycliccodes.org/} and is archived at \url{https://doi.org/10.5281/zenodo.25473074}. The 778
codes with their constructions, Magma and GAP scripts that rebuild them, the run logs and the source
code, with a 37~MB construction database that reproduces the results, are at
\url{https://doi.org/10.5281/zenodo.25472920}.
\end{abstract}

\section{Introduction}

Let $d_{\max}(n,k)$ be the largest minimum distance of a binary linear $[n,k]$ code. Grassl's tables
\cite{grassl} record the best known lower and upper bounds on $d_{\max}(n,k)$ for $n \le 256$, each
lower bound backed by an explicit construction. Many entries come from cyclic codes, either directly
or as components of constructions that combine a chain of nested codes with short auxiliary codes
\cite{sloane72,alltop84,mws}.

Exact minimum distances of all binary cyclic codes have long been tabulated for short lengths, for
example by Promhouse and Tavares for odd lengths 69 to 99 \cite{promhouse78}, and by Tomlinson et al.\
for lengths 129 to 189 \cite{tomlinson17}, who also used them as components to improve the tables.
Codes of even length have repeated roots, and their distances follow from those of codes of odd
length \cite{castagnoli91,vanlint91}. Beyond these lengths the number of cyclic codes, and the cost of
each distance computation, grow quickly, and the codes of length 255 in particular include many whose
distance is out of reach of a general-purpose minimum distance routine.

This paper describes a database of 15\,019\,032 binary cyclic codes, each with an exactly computed
minimum distance. For every length $n \le 256$ other than 252, 254 and 255 it is complete: it lists
one code from each of the 7\,855\,077 classes of codes that are equal or equivalent under a multiplier
(Section~\ref{sec:db}), and two independent checks confirm this (Section~\ref{sec:cover}). Two results
follow. No binary cyclic code of length $n \le 256$ other than 255 has a minimum distance above the
lower bound of \cite{grassl}; for lengths 252 and 254, which the database does not list completely,
this follows from the repeated-root theorem. At length 255, cyclic codes beat the tables in exactly 24
cells, and the best distance of a cyclic code is determined in each of them. Feeding the codes of odd
length to Constructions X, XX and Y1 and to the standard modifications gives 778 improvements to the
tables.

Our contributions are:
\begin{itemize}
\item the database itself (Section~\ref{sec:db}), complete for every length $n \le 256$ other than
252, 254 and 255, with a web site for browsing it \cite{website} and an archived copy \cite{dataset};
\item two results on binary cyclic codes of length up to 256: none of length other than 255 improves
the lower bounds of \cite{grassl}, and the 24 cells of length 255 where cyclic codes do are settled
(Section~\ref{sec:cover});
\item an exact minimum distance algorithm for binary cyclic codes (Section~\ref{sec:alg}), described in
full in \cite{dupalg}, now with a second enumeration kernel that solves the hardest codes of length
255 in about an hour with a memory budget of 54~GiB;
\item 778 binary linear codes that improve the lower bounds of \cite{grassl}, each with an explicit
construction and scripts that rebuild it (Sections~\ref{sec:constr} and~\ref{sec:results}).
\end{itemize}

\paragraph{Changes from the first version} The first version of this paper (arXiv:2612.07889v1)
described a database of 39\,010 binary cyclic codes of odd length up to 255, collected as construction
components, and 666 improved codes. This version extends the database to every class of cyclic codes
of length up to 256 except 252, 254 and 255, replaces the depth-based coverage analysis by a proof of
completeness and adds the two results above (Section~\ref{sec:cover}), describes the new enumeration
kernel (Section~\ref{sec:alg}), states the dimension of Construction~Y1 exactly and extends it to three
dual codewords (Section~\ref{sec:constr}), and reports 778 improved codes, a superset of the 666
(Section~\ref{sec:results}).

\section{The database}\label{sec:db}

\paragraph{Records} Each line of \code{cyclicCodeDatabase.txt} describes one code:
\begin{center}
\code{[n, k, d] poly=<octal> weight divisor=<D>}
\end{center}
Here $g(x)$, the generator polynomial, is written in octal with the highest-order coefficient first,
$d$ is the exact minimum distance, and $D \in \{1,2,4,8,16\}$ is a divisor of every codeword weight.
$D$ is certified from the generator matrix by an inclusion--exclusion identity on intersections of
rows, not inferred from the codewords found, so it may be used in proofs. For example,
\code{[7, 3, 4] poly=35 weight divisor=4} is the simplex code of length 7. The lines are sorted by $n$,
$k$, $d$ and generator. Only $1 \le k \le n-1$ occurs: the zero code and the whole space are not
listed.

\paragraph{Coverage} The file \code{coverage.txt} accompanies the database. We call a parameter pair
$(n,k)$ a \emph{cell}. A line
\begin{center}
\code{\# cell [63, 30] complete for d >= 13 (2 classes with d >= 13; 2 of 94 classes listed)}
\end{center}
states that every class of the cell with $d \ge t$ is listed, here $t = 13$; $t = 2$ means that every
class is listed. The count of classes with $d \ge t$ lets the line be checked against the database;
the cell has 94 classes in all, 2 of which are listed. A line with \code{part $p$/$P$} makes the same
statement for the $p$-th of $P$ fixed parts into which a cell's classes are split for parallel
searches.

\paragraph{Equivalence} For $\gcd(a,n) = 1$ the multiplier $i \mapsto ai \bmod n$ maps a cyclic code
to an equivalent cyclic code. The database keeps one canonical generator for each class of codes that
are equal or equivalent under a multiplier; every member of the class has the same $n$, $k$ and $d$.
Write $n = 2^v m$ with $m$ odd. The irreducible factors of $x^n - 1$ are those of $x^m - 1$, each with
multiplicity $2^v$; a generator is a vector of exponents $0 \le e_i \le 2^v$, one per factor, and a
multiplier permutes the factors as it permutes the 2-cyclotomic cosets modulo $m$. With the factors
ordered by degree and then by value, the canonical generator of a class is the member whose exponent
vector is smallest, compared from the last factor for odd $n$ and from the first for even $n$.

\paragraph{How the database was built} The database is the merge, by the command \code{sortcodes=} of
\code{cyclicSearch} \cite{zenodo}, of the output of many runs of its search step. A run examines the
classes of each cell it visits and keeps a code when its distance reaches the cell's target; when it
has decided every class of a cell, or of a part of one, it writes a coverage line. Most codes come
from runs whose target is 2 in every cell (option \code{btadjust=-999}), which therefore list every
class: all lengths up to 256 except 252 (stopped in the cell $k = 75$), 254 and 255, and the cells of length
255 with $k \le 55$ or $k \ge 201$. The other cells of length 255 were searched with targets near the
table's lower bound. Codes kept by the runs of the first version, whose targets depended on how far
below the table a code could be and still help a construction, and the codes whose exact distance
the construct step proved while answering its own distance questions, complete the database. The
merge of 20 December 2026 read 23\,612\,624 code lines, and the exact distances of 7\,325 codes from
3\,996\,088 check lines of construct logs. It kept 15\,019\,032 classes and removed 8\,600\,917 lines
that were equal or multiplier-equivalent to another, with no conflicting distances and no invalid
generators. Where two lines gave different certified divisors for the same class (33 classes), the
larger was kept. The merge also keeps a coverage line only if the number of listed classes with
$d \ge t$ equals the count it states.

\paragraph{Contents} Table~\ref{tab:contents} shows what the database lists, and
Table~\ref{tab:gap} how the distances compare with the tables. Certified divisors are $D = 1$ for
3\,994\,897 codes, $2$ for 9\,850\,616, $4$ for 1\,160\,110, $8$ for 12\,644 and $16$ for 765.

\begin{table}[htbp]
\centering
\begin{minipage}[t]{0.48\linewidth}
\centering
\caption{Codes in the database.}\label{tab:contents}
\begin{tabular}{@{}lr@{}}
\toprule
Lengths & Codes \\
\midrule
$n \le 256$, except 252, 254, 255 & 7\,855\,077 \\
$n = 252$ & 5\,220\,430 \\
$n = 254$ & 0 \\
$n = 255$ & 1\,943\,370 \\
$257 \le n \le 263$ & 155 \\
\midrule
Total & 15\,019\,032 \\
\quad of even length & 12\,475\,305 \\
\quad of odd length & 2\,543\,727 \\
\bottomrule
\end{tabular}
\end{minipage}\hfill
\begin{minipage}[t]{0.48\linewidth}
\centering
\caption{Distance relative to the lower bound $L(n,k)$ of \cite{grassl} (snapshot of 29 November
2026; the 15\,018\,877 codes of length up to 256).}\label{tab:gap}
\begin{tabular}{@{}lr@{}}
\toprule
$d - L(n,k)$ & Codes \\
\midrule
$+3$ or $+4$ & 59 \\
$+1$ or $+2$ & 4\,920 \\
$0$ & 23\,946 \\
$-1$ or $-2$ & 180\,811 \\
$-3$ or below & 14\,809\,141 \\
\bottomrule
\end{tabular}
\end{minipage}
\end{table}

The 4\,979 codes above the bound all have length 255; they fall in the 24 cells of
Table~\ref{tab:cyclic}.

\section{Coverage of the database}\label{sec:cover}

Completeness is checked in two independent ways. The first is the coverage file of
Section~\ref{sec:db}: each search run states which classes it decided, and the merge checks every
statement that carries a count against the codes listed. The second is a separate set of programs,
sharing no code with \code{cyclicSearch}. They count the classes of every cell by Burnside's lemma,
acting with the multipliers on the exponent vectors over the 2-cyclotomic cosets of the odd part of
$n$; for odd $7 \le n \le 253$ and $2 \le k \le n-2$ the count reproduces the 599\,950 classes found by
the programs of the first version. They read every line of the database, check that $g(x)$ divides
$x^n - 1$, has degree $n - k$ and constant term 1, and compute a canonical generator for the line's
class independently, as the smallest image $\gcd(g(x^u) \bmod (x^n - 1),\, x^n - 1)$ over the
multipliers $u$. No two lines are equivalent, and in every cell that a coverage line declares
complete, the number of lines equals the number of classes. Table~\ref{tab:cover} summarizes the
result.

\begin{table}[htbp]
\centering
\caption{Classes of binary cyclic codes and the database ($1 \le k \le n-1$).}\label{tab:cover}
\small
\begin{tabular}{@{}lrrl@{}}
\toprule
Lengths & Classes & Listed & Coverage \\
\midrule
$2 \le n \le 256$, except 252, 254, 255 & 7\,855\,077 & 7\,855\,077 & complete (252 lengths, 14\,810 cells) \\
$252$ & 204\,171\,873 & 5\,220\,430 & complete for $k \le 74$ (5\,090\,818 classes); \\
 & & & $k = 75$: 129\,612 of 529\,973 classes \\
$254$ & 64\,573\,624 & 0 & none \\
$255$ & 2\,149\,134\,718 & 1\,943\,370 & 109 cells complete ($k \le 55$, $k \ge 201$); \\
 & & & 145 cells complete for $d \ge t$ (Table~\ref{tab:thr}) \\
\bottomrule
\end{tabular}
\end{table}

\begin{table}[htbp]
\centering
\caption{The 145 cells of length 255 that are complete above a threshold $t$: $t$ relative to the
table's lower bound $L$.}\label{tab:thr}
\begin{tabular}{@{}lrrrrrr@{}}
\toprule
$t - L$ & $-2$ & $-1$ & $0$ & $+1$ & $+2$ & $+3$ \\
Cells & 1 & 22 & 44 & 71 & 5 & 2 \\
\bottomrule
\end{tabular}
\end{table}

\begin{proposition}\label{prop:nobeat}
No binary cyclic code of length $n \le 256$, $n \ne 255$, has a minimum distance above the lower
bound $L(n,k)$ of \cite{grassl} (snapshot of 29 November 2026).
\end{proposition}

\begin{proof}
For the complete lengths, every class is listed: 4\,332 of the 7\,855\,077 classes tie the lower
bound and all the others are below it. For lengths 252 and 254 we use the repeated-root theorem of
Castagnoli, Massey, Schoeller and von Seemann \cite[Lemma~1 and Theorem~1]{castagnoli91}. Let $n = 2^v m$ with $m$
odd, and $g = \prod f_i^{e_i}$ with $f_i$ the irreducible factors of $x^m - 1$. For $0 \le t < 2^v$
let $\bar C_t$ be the cyclic code of length $m$ generated by the product of the $f_i$ with $e_i > t$.
Then
\[
d(C) = \min \{\, P_t \, d(\bar C_t) : 0 \le t < 2^v,\ \bar C_t \ne \{0\} \,\}, \qquad
P_t = 2^{\mathrm{wt}(t)},
\]
where $\mathrm{wt}(t)$ is the number of ones in the binary expansion of $t$. Lemma~1 gives the
inequality $\le$ for every $t$, and Theorem~1 equality for some $t$. Castagnoli et al.\ take $n$ to be
the least length with $g \mid x^n - 1$, but the proof of Lemma~1 uses only $g \mid x^n - 1$, and the
inequality is all that this proof needs. For $v = 1$ the formula is van Lint's description of $C$ as a $|u|u+v|$ construction from two cyclic codes of length $m$
\cite{vanlint91}. The codes satisfy $\bar C_0 \subseteq \bar C_1 \subseteq \cdots$, and their
dimensions add up to $k$. Hence $d(C) \le B(n,k)$, the largest value of $\min_t P_t\, D(m, k_t)$ over
nondecreasing sequences $(k_t)$ of dimensions of cyclic codes of length $m$ with sum $k$, where
$D(m,j)$ is the best distance of a cyclic $[m,j]$ code (known exactly, since every odd length up to
253 is complete), $D(m,0) = \infty$ and $D(m,m) = 1$. For every even $n \le 256$, 252 ($m = 63$) and
254 ($m = 127$) included, $B(n,k) \le L(n,k)$ for every $k$.
\end{proof}

The same theorem checks the database: for every one of the 12\,475\,305 codes of even length, it
gives exactly the listed distance from the listed distances of codes of odd length
(Section~\ref{sec:verify}). For odd $7 \le n \le 253$ the proposition was also confirmed by the
checking programs of the first version, independently of \code{cyclicSearch}: by information set
decoding (Lee--Brickell with $p = 2$ \cite{lb88}), checked to give multiples of the generator, they
found a codeword of weight at most $L(n,k)$ in every one of the 599\,950 classes with
$2 \le k \le n-2$.

\begin{proposition}\label{prop:255}
A binary cyclic code of length 255 has a minimum distance above the lower bound $L(255,k)$ of
\cite{grassl} exactly in the 24 cells of Table~\ref{tab:cyclic}, and the largest distance of a cyclic
code in each of these cells is the value $d$ given there.
\end{proposition}

\begin{proof}
Every cell of length 255 has a whole-cell coverage line: every class with $d \ge t$ is listed. In
each of the 24 cells of Table~\ref{tab:cyclic}, $t \le d + 1$, so no class has a distance above the
best one listed. In every other cell, $t \le L + 1$ and no listed code exceeds $L$, so no cyclic code
there beats the table. The last cell to be closed was $[255,99]$, where $L = 47$: a search of all
15\,662\,528 classes against the target 47 (1\,138\,711 candidates, 2\,926 seconds on 32 threads)
found exactly 3 classes with $d = 47$ and none above.
\end{proof}

Where $t \le d$, the number of classes attaining $d$ in Table~\ref{tab:cyclic} is exact; for
$k = 92$, 93, 100 and 101, where $t = d + 1$, it is a lower bound. The merge rechecks every coverage
line that carries a count against the codes listed, and the threshold of every cell of length 255
rests on such lines. The 18\,485 coverage lines without a count, from the earliest complete runs, are
taken unchecked; they are for lengths other than 255, and the only claims that rest on them alone,
those for length 252 with $k \le 74$, are confirmed by the independent count.

\section{Computing the minimum distance}\label{sec:alg}

The algorithm is described and proven correct in \cite{dupalg}; we summarize it here.

\paragraph{Enumeration} The code is put in systematic form with information set $\{0,\dots,k-1\}$, and
codewords are enumerated by information weight $\ell = 1, 2, \dots$, as in the Brouwer--Zimmermann
method \cite{grassl06}. A codeword of weight $w$ found along the way is an upper bound $d \le w$. Where
Brouwer--Zimmermann derives a lower bound from several disjoint information sets, we use the cyclic
automorphism: the $n$ cyclic shifts of a codeword are codewords of the same weight, and the search
may choose which shift to look for.

\paragraph{The staircase} The cycle lemma of Dvoretzky and Motzkin \cite{dm47} gives the following.

\begin{theorem}[\cite{dupalg}]
Every nonzero binary word $c$ of length $n$ and weight $w$ has a cyclic shift whose support
$s_1 < s_2 < \cdots$ within the information window satisfies $s_t \ge \lceil tn/w \rceil - 1$ for all
$t$. Words attaining every rung exist, so no rung can be raised.
\end{theorem}

It is therefore enough to enumerate the sets of information rows that satisfy this staircase for the
target weight; every lighter codeword, if one exists, has a shift among them. This keeps the
algorithm exact while removing most of the search space. On a doubly-even $[255,56]$ code with
$d = 72$, the enumeration takes $1.01 \times 10^{12}$ codeword evaluations against
$6.57 \times 10^{14}$ for a Brouwer--Zimmermann enumeration over $\lfloor n/k \rfloor$ disjoint
information sets, a factor of 651; for $[255,71]$ with $d = 63$ the factor is 1\,393 \cite{dupalg}.

\paragraph{Further reductions} When the certified weight divisor is $D > 1$, every bound is rounded to
a multiple of $D$ and only those weights are sought. An even code whose augmented code has a
transitive extension, as affine-invariant codes do \cite{klp67}, is handled through the augmented
code: $[255,144,32]$ is settled by the search on $[255,145]$. Upper bounds are found
cheaply by information set decoding \cite{lb88} before the exact search starts. For prime $n$ a second,
independent certificate based on the code's multipliers is available.

\paragraph{Join levels} The expensive levels of the enumeration now run on a second kernel
\cite{dupkernel,duptheory}. A join level cuts the information rows into a head, a middle and a tail,
and lists the admissible subsets of each range once, each with a key made of a few leading parity
coordinates and 64 or 128 further parity coordinates; a subset of the level is one entry from each
list. The staircase allows only a few patterns of ones in the key of a word the level must find, so
every tail entry is filed in a table under each key it can complete, and a pair of a head entry and
a middle entry costs a single lookup, whose bucket is compared eight entries at a time with AVX-512
instructions. The tables are built for one chunk of the key space at a time, so that they stay in the
cache, and a level is a chain of passes with shrinking tails, chosen by a cost model. A join level
enumerates exactly the subsets that a staircase level does and applies the same caps, so the theorem
above and its proof are unchanged; only the witness of a given weight may differ. The number of
codewords examined is unchanged, but the kernel evaluations for $[255,145]$ fall from
$1.19 \times 10^{17}$ to $1.09 \times 10^{15}$. The lists of a join pass may take a quarter of the
memory budget, so the gain depends on the memory: with the first version's budget of 16\,384~MiB,
the last level of $[255,145]$ runs on the slot kernel as before, and the kernel evaluations are
$1.51 \times 10^{16}$.

\paragraph{Cost} Table~\ref{tab:cost} gives measured times for some of the length-255 codes on a
16-core AMD Ryzen~9 9950X3D2. The hardest, $[255,145,31]$ and its even subcode $[255,144,32]$, are
settled by the same search, which took about 56 hours with the first version's program and now takes
about 1.1 hours with the default memory budget. With the first version's budget it takes 12.3 hours:
levels 1 to 15 take about an hour instead of 43 hours, but level 16 runs on the slot kernel, in
40\,283~s against 44\,093~s in the first version, instead of 357~s as a join level.

\begin{table}[htbp]
\centering
\caption{Measured run times on a 16-core AMD Ryzen~9 9950X3D2 (32 threads, AVX-512), with the
program of the first version (release 102) and of this one (release 114).\textsuperscript{a}}
\label{tab:cost}
\begin{tabular}{@{}lrrr@{}}
\toprule
Code & Codewords examined & \multicolumn{2}{c}{Seconds} \\
\cmidrule(l){3-4}
 & & v1 (102) & v2 (114) \\
\midrule
$[255,56,72]$ & $1.01 \times 10^{12}$ & 1.1 & 0.40 \\
$[255,71,63]$ & $4.22 \times 10^{14}$ & 65.8 & 25.5 \\
$[255,145,31]$ & $3.99 \times 10^{19}$ & 224\,694\rlap{\textsuperscript{b}} & 3\,867 \\
$[255,144,32]$ (via $[255,145]$) & $3.99 \times 10^{19}$ & 200\,361 & 3\,865 \\
$[191,96,27]$ (quadratic residue) & $6.82 \times 10^{12}$ & 1.7 & 0.21 \\
\bottomrule
\multicolumn{4}{@{}p{0.9\linewidth}@{}}{\footnotesize \textsuperscript{a}Memory budget for the
index and slot tables: 16\,384 MiB in the runs of release 102, 55\,699 MiB (the default, 90\% of the
memory) in those of release 114. With the 16\,384 MiB budget, release 114 takes
44\,307 seconds for $[255,145,31]$. \textsuperscript{b}Measured on a Ryzen~9 9950X, whose level-3
cache is 32~MiB per eight cores instead of 96~MiB; the row below is the same search on the
9950X3D2.}
\end{tabular}
\end{table}

\section{Constructions}\label{sec:constr}

The auxiliary codes are taken from \cite{grassl}. Let $C_1 \supset C_2$ be codes of length $n$,
dimensions $k_1 > k_2$ and distances $d_1 < d_2$.

\paragraph{Construction X \cite{sloane72}} With an auxiliary $[n_a, k_1-k_2, e]$ code, Construction~X
gives an $[n + n_a,\; k_1,\; \ge \min(d_2,\, d_1 + e)]$ code.

\paragraph{Construction XX \cite{alltop84}} With $C_2, C_3 \subset C_1$, $C_4 = C_2 \cap C_3$, and
auxiliary codes $[n_2, k_1-k_2, e_2]$ and $[n_3, k_1-k_3, e_3]$, XX gives an
$[n + n_2 + n_3,\; k_1,\; \ge \min(d_4,\, d_2 + e_3,\, d_3 + e_2,\, d_1 + e_2 + e_3)]$ code.

\paragraph{Construction Y1 \cite{mws}} Shortening an $[n,k,d]$ code $C$ on a set $T$ of $u$
coordinates gives an $[n-u,\, k-u+r,\, \ge d]$ code, where $r$ is the dimension of the space of
codewords of $C^\perp$ supported in $T$: the projection of $C$ onto $T$ has rank $u-r$. Construction~Y1
takes $T$ to be the support of a dual codeword of weight $w$. Then $r \ge 1$, so the dimension is at
least $k-w+1$, the value usually quoted. It equals $k-w+1$ when the codeword has minimum weight in
$C^\perp$, since any other nonzero dual codeword supported in $T$, and its sum with the first, would
both be lighter. Otherwise it can be larger. For example, the cyclic $[9,6,2]$ code generated by
$x^3+1$ consists of the words of even weight on each residue class of positions modulo~3. Two of
its three weight-3 dual codewords add up to one of weight 6, and shortening on the support of that
codeword leaves the $[3,2,2]$ even-weight code: $r = 2$, one dimension more than $k-w+1$. We take $T$
as the union of the supports of up to three dual codewords: a light one and up to two of its images
under automorphisms of the dual (a cyclic shift composed with a multiplier that fixes the dual), each
chosen to add the fewest new coordinates. $r$ is computed exactly for each candidate set, the support
of a single codeword included, so a set that holds more independent dual codewords than it was built
from is credited with all of them.

\paragraph{Modifications} Each new code is then extended, punctured, shortened, padded, or replaced
by a subcode wherever that gives a further improvement.

For cyclic codes, the chains $C_1 \supset C_2$ needed by X and XX come for free: the cyclic codes of
length $n$ are ordered by divisibility of their generator polynomials.

\paragraph{Input and settings} The construct step takes the codes of odd length only; the 12\,475\,305
codes of even length are skipped. Codes that no construction could use to beat the table are not
used as components (option \code{prune=1}): 71\,154 of the 2\,543\,727 codes of odd length are kept,
and the distances of 403\,458 others are still used when a construction asks about an
equivalent code, such as a subcode, a supercode, a dual, or the sum or intersection of two codes. The
option \code{prunewrite=} writes these 474\,612 codes to a file of 37~MB,
\code{constructDatabase.txt}, on which a construct run with the same bounds table and settings gives
the same results as on the whole database (Section~\ref{sec:verify}). Distance questions whose
estimated cost exceeds a limit are skipped (\code{maxcost=1000000}; 622\,523 questions in the
run reported here), so the 778 improvements are a lower bound for what this database can give with
this table.

\section{Results}\label{sec:results}

The construction step produced 778 binary linear codes that improve the lower bounds of \cite{grassl}
(snapshot of 29 November 2026), including all 666 of the first version; the code for $[240,56]$ now
has distance 64 instead of 63 (the table has 62). Their lengths run from 108 to 256 and their
dimensions from 36 to 147. Table~\ref{tab:sum} shows how they arise, and Table~\ref{tab:gain} how large
the gains are. The file \code{construct.log} \cite{zenodo} lists every code with its construction,
its components and their database lines.

\begin{table}[htbp]
\centering
\begin{minipage}[t]{0.55\linewidth}
\centering
\caption{How the 778 codes arise (first version in parentheses).}\label{tab:sum}
\begin{tabular}{@{}lrr@{}}
\toprule
Source & \multicolumn{2}{c}{Codes} \\
\midrule
Cyclic codes of length 255, directly & 22 & (22) \\
Construction X (lengths 141, 195) & 13 & (13) \\
Construction XX (lengths 127, 195) & 13 & (13) \\
Construction Y1, one dual codeword & 19 & (12) \\
Construction Y1, two dual codewords & 9 & (4) \\
Construction Y1, three dual codewords & 3 & (0) \\
Extending & 359 & (329) \\
Shortening & 221 & (174) \\
Puncturing & 73 & (52) \\
Padding & 41 & (42) \\
Subcode & 5 & (5) \\
\midrule
Total & 778 & (666) \\
\bottomrule
\end{tabular}
\end{minipage}\hfill
\begin{minipage}[t]{0.4\linewidth}
\centering
\caption{Gain over the table's lower bound.}\label{tab:gain}
\begin{tabular}{@{}rrr@{}}
\toprule
Gain & \multicolumn{2}{c}{Codes} \\
\midrule
1 & 417 & (315) \\
2 & 339 & (329) \\
3 & 17 & (17) \\
4 & 5 & (5) \\
\bottomrule
\end{tabular}
\end{minipage}
\end{table}

\paragraph{Cyclic codes} Table~\ref{tab:cyclic} lists the 24 cells where a cyclic code of length 255
beats the table directly; by Proposition~\ref{prop:255} there are no others, and $d$ is the best
distance of a cyclic code in each. In 22 of them the cyclic code is also the best code we have for
that cell; for $[255,69]$ and $[255,141]$ a modification of a neighbouring cyclic code does one
better. All 24 cells have $56 \le k \le 145$; six have $k \ge 100$.

\begin{table}[htbp]
\centering
\caption{Cells $(255,k)$ in which a cyclic code exceeds the lower bound $L$ of \cite{grassl}. $d$ is
the best distance of a cyclic code in the cell, $U$ the table's upper bound, $D$ the certified weight
divisor of a code attaining $d$,\textsuperscript{a} and \#\ the number of inequivalent cyclic codes
attaining $d$ (${\ge}$: a lower bound, see Section~\ref{sec:cover}).}
\label{tab:cyclic}
\small
\begin{tabular}{@{}rrrrrr@{\qquad}rrrrrr@{}}
\toprule
$k$ & $d$ & $L$ & $U$ & $D$ & \# & $k$ & $d$ & $L$ & $U$ & $D$ & \# \\
\midrule
56 & 72 & 68 & 95 & 4 & 34     & 74 & 58 & 56 & 84 & 2 & 1\,260 \\
57 & 71 & 68 & 94 & 1 & 12     & 75 & 58 & 56 & 84 & 1 & 20 \\
58 & 70 & 66 & 93 & 2 & 10     & 76 & 58 & 56 & 84 & 2 & 294 \\
59 & 68 & 66 & 92 & 1 & 31     & 77 & 57 & 56 & 84 & 1 & 53 \\
60 & 68 & 66 & 92 & 4 & 354    & 85 & 55 & 54 & 80 & 1 & 13 \\
61 & 67 & 66 & 92 & 1 & 95     & 92 & 50 & 48 & 76 & 2 & ${\ge}\,66$ \\
69 & 63 & 62 & 88 & 1 & 457    & 93 & 49 & 48 & 76 & 1 & ${\ge}\,1$ \\
70 & 64 & 62 & 87 & 2 & 1      & 100 & 48 & 46 & 72 & 4 & ${\ge}\,42$ \\
71 & 63 & 61 & 86 & 1 & 1      & 101 & 47 & 46 & 72 & 1 & ${\ge}\,1$ \\
72 & 60 & 58 & 86 & 2 & 1\,244 & 140 & 32 & 30 & 48 & 2 & 4 \\
73 & 60 & 57 & 85 & 1 & 3      & 141 & 31 & 30 & 48 & 1 & 4 \\
   &    &    &    &   &        & 144 & 32 & 30 & 46 & 2 & 1 \\
   &    &    &    &   &        & 145 & 31 & 30 & 46 & 1 & 1 \\
\bottomrule
\multicolumn{12}{@{}p{0.85\linewidth}@{}}{\footnotesize \textsuperscript{a}The codes attaining $d$
have the same $D$ in every cell but two: for $k = 60$, 126 have $D = 2$ and 228 have $D = 4$; for
$k = 72$, 1\,238 have $D = 2$ and 6 have $D = 4$.}
\end{tabular}
\end{table}

\paragraph{Constructions} Table~\ref{tab:prim} lists the 57 improvements produced by Constructions X,
XX and Y1. The remaining 699 are modifications of these and of the cyclic codes.

\paragraph{Where the new codes come from} The 112 new cells, and the higher distance in $[240,56]$, all
stem from 15 new results of Construction~Y1 on cyclic codes of length 255: 7 with one dual codeword
(among them $[240,56,64]$), 5 with two and 3 with three. The other 98 new cells are modifications of
these. No Construction X or XX result is new. Eight of the 15 come from components that the first
version's database did not have: two inequivalent $[255,84,56]$ codes (labelled a and b in
Table~\ref{tab:prim}) and a $[255,92,50]$ code. The other seven come from components that it did have,
$[255,178,22]$, $[255,70,64]$, $[255,91,51]$ and $[255,162,26]$. Their gain comes from the program
and its settings, not from the larger database: a run of this release on the first version's
database, with \code{maxcost=1000000}, improves 715 cells and finds all seven. They give 49 of the
112 new cells, 45 of them with the distance found here, and $[240,56,64]$. The other 63 new cells,
and a distance one higher in $[234,73]$, $[235,74]$, $[236,75]$ and $[237,76]$, need the larger
database. Of these 63, 33 are also found with the first version's limit, \code{maxcost=20000} (699
cells in all); the other 30, and the four higher distances, need both the larger database and the
higher limit.

\begin{small}
\begin{longtable}{@{}lrl@{}}
\caption{Improvements from Constructions X, XX and Y1. $L$ is the table's lower bound. Components
are cyclic codes from the database; auxiliary codes are from \cite{grassl}. An exponent 2 means that
both codes of the pair have these parameters. The superscripts a and b mark two inequivalent
$[255,84,56]$ codes that the first version's database did not have; the unmarked $[255,84,56]$ code
is the one it had.}\label{tab:prim}\\
\toprule
Code & $L$ & Construction and components \\
\midrule
\endfirsthead
\toprule
Code & $L$ & Construction and components \\
\midrule
\endhead
\bottomrule
\endfoot
$[109,46,22]$ & 21 & Y1 from $[127,63,22]$, dual word of weight 18 \\
$[115,39,27]$ & 26 & Y1 from $[127,50,27]$, dual word of weight 12 \\
$[143,64,25]$ & 24 & XX: $[127,64,21] \supset [127,57,23], [127,57,23] \supset [127,50,27]$; aux $[8,7,2]^2$ \\
$[145,72,23]$ & 22 & X: $[141,72,21] \supset [141,69,24]$; aux $[4,3,2]$ \\
$[146,42,37]$ & 36 & XX: $[127,42,32] \supset [127,35,36]^2 \supset [127,28,40]$; aux $[7,7,1], [12,7,4]$ \\
$[147,43,37]$ & 36 & XX: $[127,43,31] \supset [127,36,35]^2 \supset [127,29,39]$; aux $[8,7,2], [12,7,4]$ \\
$[150,42,39]$ & 38 & XX: $[127,42,32] \supset [127,35,36]^2 \supset [127,28,40]$; aux $[11,7,3], [12,7,4]$ \\
$[151,43,39]$ & 38 & XX: $[127,43,31] \supset [127,36,35]^2 \supset [127,29,39]$; aux $[12,7,4]^2$ \\
$[155,36,45]$ & 44 & XX: $[127,36,35] \supset [127,28,40], [127,29,43] \supset [127,21,48]$; aux $[9,8,2], [19,7,8]$ \\
$[157,42,41]$ & 40 & XX: $[127,42,32] \supset [127,35,36]^2 \supset [127,28,44]$; aux $[15,7,5]^2$ \\
$[159,36,47]$ & 46 & XX: $[127,36,35] \supset [127,28,40], [127,29,43] \supset [127,21,48]$; aux $[13,8,4], [19,7,8]$ \\
$[159,43,41]$ & 40 & XX: $[127,43,31] \supset [127,35,36], [127,36,35] \supset [127,28,44]$; aux $[17,8,6], [15,7,5]$ \\
$[160,86,22]$ & 21 & Y1 from $[255,178,22]$, three dual words of weight 51 (95 coordinates) \\
$[165,118,14]$ & 13 & Y1 from $[255,206,14]$, two dual words of weight 60 (90 coordinates) \\
$[174,36,51]$ & 50 & XX: $[127,36,35] \supset [127,22,43], [127,29,43] \supset [127,15,55]$; aux $[28,14,8], [19,7,8]$ \\
$[176,101,22]$ & 21 & Y1 from $[255,178,22]$, two dual words of weight 51 (79 coordinates) \\
$[195,147,14]$ & 13 & Y1 from $[255,206,14]$, dual word of weight 60 \\
$[197,58,45]$ & 44 & X: $[195,58,44] \supset [195,56,46]$; aux $[2,2,1]$ \\
$[199,65,43]$ & 42 & X: $[195,65,42] \supset [195,61,43]$; aux $[4,4,1]$ \\
$[199,68,41]$ & 40 & X: $[195,68,40] \supset [195,64,42]$; aux $[4,4,1]$ \\
$[199,135,18]$ & 17 & Y1 from $[255,190,18]$, dual word of weight 56 \\
$[200,55,49]$ & 48 & X: $[195,55,47] \supset [195,51,49]$; aux $[5,4,2]$ \\
$[200,71,39]$ & 38 & XX: $[195,71,35] \supset [195,69,39], [195,70,38] \supset [195,68,40]$; aux $[2,2,1], [3,1,3]$ \\
$[201,69,41]$ & 40 & X: $[195,69,39] \supset [195,64,42]$; aux $[6,5,2]$ \\
$[202,45,55]$ & 54 & X: $[195,45,52] \supset [195,41,56]$; aux $[7,4,3]$ \\
$[202,56,49]$ & 48 & X: $[195,56,46] \supset [195,52,50]$; aux $[7,4,3]$ \\
$[204,67,43]$ & 42 & XX: $[195,67,39] \supset [195,63,41], [195,66,40] \supset [195,62,44]$; aux $[7,4,3], [2,1,2]$ \\
$[204,70,41]$ & 40 & XX: $[195,70,38] \supset [195,66,40], [195,68,38] \supset [195,64,42]$; aux $[7,4,3], [2,2,1]$ \\
$[204,128,22]$ & 21 & Y1 from $[255,178,22]$, dual word of weight 51 \\
$[206,44,57]$ & 56 & X: $[195,44,52] \supset [195,40,58]$; aux $[11,4,5]$ \\
$[206,57,49]$ & 48 & X: $[195,57,44] \supset [195,53,49]$; aux $[11,4,5]$ \\
$[209,117,26]$ & 25 & Y1 from $[255,162,26]$, dual word of weight 46 \\
$[216,62,49]$ & 48 & X: $[195,62,44] \supset [195,50,50]$; aux $[21,12,5]$ \\
$[218,64,49]$ & 48 & X: $[195,64,42] \supset [195,52,50]$; aux $[23,12,7]$ \\
$[219,65,49]$ & 48 & X: $[195,65,41] \supset [195,53,49]$; aux $[24,12,8]$ \\
$[228,60,56]$ & 54 & Y1 from $[255,84,56]^{\mathrm b}$, three dual words of weight 12 (27 coordinates) \\
$[230,70,50]$ & 48 & Y1 from $[255,92,50]$, three dual words of weight 10 (25 coordinates) \\
$[232,49,64]$ & 63 & Y1 from $[255,70,64]$, two dual words of weight 15 (23 coordinates) \\
$[232,63,56]$ & 55 & Y1 from $[255,84,56]^{\mathrm a}$, two dual words of weight 13 (23 coordinates) \\
$[234,65,56]$ & 55 & Y1 from $[255,84,56]^{\mathrm b}$, two dual words of weight 12 (21 coordinates) \\
$[239,76,51]$ & 50 & Y1 from $[255,91,51]$, dual word of weight 16 \\
$[240,56,64]$ & 62 & Y1 from $[255,70,64]$, dual word of weight 15 \\
$[240,64,57]$ & 56 & Y1 from $[255,77,57]$, two dual words of weight 10 (15 coordinates) \\
$[240,70,56]$ & 55 & Y1 from $[255,84,56]$, dual word of weight 15 \\
$[240,79,50]$ & 48 & Y1 from $[255,92,50]$, two dual words of weight 10 (15 coordinates) \\
$[242,72,56]$ & 55 & Y1 from $[255,84,56]^{\mathrm a}$, dual word of weight 13 \\
$[243,73,56]$ & 55 & Y1 from $[255,84,56]^{\mathrm b}$, dual word of weight 12 \\
$[245,48,72]$ & 70 & Y1 from $[255,56,72]$, two dual words of weight 5 (10 coordinates) \\
$[245,52,68]$ & 66 & Y1 from $[255,60,68]$, two dual words of weight 5 (10 coordinates) \\
$[245,67,58]$ & 56 & Y1 from $[255,76,58]$, dual word of weight 10 \\
$[245,68,57]$ & 56 & Y1 from $[255,77,57]$, dual word of weight 10 \\
$[245,83,50]$ & 49 & Y1 from $[255,92,50]$, dual word of weight 10 \\
$[246,48,72]$ & 70 & Y1 from $[255,56,72]$, dual word of weight 9 \\
$[246,52,68]$ & 66 & Y1 from $[255,60,68]$, dual word of weight 9 \\
$[248,50,72]$ & 69 & Y1 from $[255,56,72]$, dual word of weight 7 \\
$[250,52,72]$ & 69 & Y1 from $[255,56,72]$, dual word of weight 5 \\
$[250,56,68]$ & 66 & Y1 from $[255,60,68]$, dual word of weight 5 \\
\end{longtable}
\end{small}

\section{Verification}\label{sec:verify}

A distance claim $d = \delta$ has two halves. The upper bound $d \le \delta$ rests on a codeword of
weight $\delta$; the program checks every such witness against the generator before reporting it, and
the run logs \cite{zenodo} print it, so anyone can confirm it at negligible cost. The lower bound
rests on the exhaustive enumeration of Section~\ref{sec:alg}, whose correctness is a theorem
\cite{dupalg}. The implementation has been compared with brute-force enumeration wherever enumeration
is feasible, including every binary cyclic code of dimension at most 16 at ten lengths up to 63
(7\,038 runs, three splits and three pruning depths) and 1\,578 cyclic codes of lengths 7 to 255 with
$k \le 16$ under every search mode, with no disagreement. Facts used in a proof are rechecked at run
time: a generator must divide $x^n - 1$, a codeword lighter than a BCH bound stops the program, and the
final weight is checked against the certified divisor. The program also reproduces published
distances, among them the $[191,96,27]$ quadratic residue code used as an example in the Magma
handbook.

\paragraph{Independent checks} Four checks use programs that share no code with
\code{cyclicSearch}. The first is the completeness check of Section~\ref{sec:cover}. The second uses
the repeated-root theorem of Section~\ref{sec:cover} to recompute the distance of every code of even
length. For each of the 12\,475\,305 codes of even length in the database we factored the generator
over the factors of $x^m - 1$ (computed with GAP), formed the codes $\bar C_t$ and looked up their
distances among the database codes of odd length, each entered with all its multiplier images. The
formula $\min_t 2^{\mathrm{wt}(t)} d(\bar C_t)$ gives exactly the listed distance for every one of
them. \code{cyclicSearch} computes the distances of even length with its general enumeration and does
not use the theorem, so this checks 12.5 million distances against the 46\,768 distances of odd
length on which they depend. The formula itself agreed with an enumeration of all codewords for the
1\,256 codes of even length $n \le 64$ and $k \le 18$. The third is the check of the first version
(Section~\ref{sec:cover}), which found a codeword of weight at most $L(n,k)$ in every class of odd
length $7 \le n \le 253$. The fourth recomputes a random sample with \code{MinimumWeight} of Guava in
GAP: of 2\,000 codes drawn from the 46\,364 database codes of odd length $7 \le n \le 127$, it gave
the listed distance for 1\,957 and did not finish within 300 seconds for the other 43, all of lengths
77 to 99.

\paragraph{Constructions} The scripts \code{construct.mag} and \code{construct.g} \cite{zenodo}
rebuild all 778 codes in Magma \cite{magma} and in GAP/Guava. We ran \code{construct.g} with GAP 4.16.1
and Guava: it builds all 1\,054 results of the run and checks the length and dimension of each, in 17.8
seconds. For each of the 31 results of Construction~Y1, GAP also computed the rank of the generator
matrix on the coordinates of $T$: in every case the dimension is $k - u + r$, with $r$ equal to the
number of dual codewords used (one, two or three), as the log states. Given the component distances,
each bound follows from the theorems of Section~\ref{sec:constr}, so checking an improvement reduces
to checking the distances of its components.

\paragraph{The construction database} The construct run on the whole database of 20 December 2026
and the run on \code{constructDatabase.txt}, written from it, give the same 778 improvements by the
same 1\,054 results. Their logs \cite{zenodo} agree line for line once each input line number is
replaced by the code on that line, apart from run times and nine distance checks that report another
codeword of the same weight as the witness.

Several length-255 components, notably the codes with $k \ge 100$ in Table~\ref{tab:cyclic}, need
more than $10^{19}$ codeword evaluations even with the staircase. With the join levels this now takes
about an hour on 32 threads with a memory budget of 54~GiB, but we expect such codes to remain beyond a general-purpose minimum
distance routine in reasonable time. For these, the logs record the complete level-by-level progress
of each run. Independent confirmation, of the whole computation or of a random sample of its levels,
is welcome.

\section{Availability}

\begin{sloppypar}
The database can be browsed at \url{https://binarycycliccodes.org/} \cite{website}, which shows every
cell and every code with its details. It is archived as a dataset \cite{dataset}, in two archives with
the same content: \code{cyclicCodeDatabase-2026-12-20.zip} (306~MB) and
\code{cyclicCodeDatabase-2026-12-20.tar.xz} (247~MB). Each holds \code{cyclicCodeDatabase.txt}
(1.25~GB) and \code{coverage.txt}; SHA-256 sums are included.
\end{sloppypar}

The software release \cite{zenodo} (\code{cyclicSearch} v2.114) contains:
\begin{itemize}
\item the source code, a Linux executable, and \code{constructDatabase.txt}, the 37~MB construction
database;
\item \code{construct.log} and \code{constructOut.txt} of the run that found the 778 codes (about
240~MB each before compression), and the Magma and GAP scripts;
\item the snapshot of \cite{grassl} used for comparison;
\item the documentation, including \cite{dupalg,dupkernel,duptheory};
\item the checking programs of Sections~\ref{sec:cover} and~\ref{sec:verify}.
\end{itemize}
The source code is released under the MIT license; the data, documentation and logs under
CC-BY-4.0. The DOI \url{https://doi.org/10.5281/zenodo.24792741} always resolves to the latest release
of the software.

\section*{Acknowledgment}
We thank a reader for pointing out that $k-w+1$ can underestimate the dimension in
Construction~Y1, and for the example of the $[9,6,2]$ code.

\section*{Use of AI tools}
The algorithms and search design were developed by the author and include contributions from AI
services. AI coding assistants were used to write and debug parts of the program, the database merge
tools, the web site and the documentation. The checking programs of Sections~\ref{sec:cover}
and~\ref{sec:verify} were written with an AI assistant.


\end{document}